\PassOptionsToPackage{sort}{natbib}
\documentclass[twocolumn]{aastex631}
\setcitestyle{numbers,square,comma}
\usepackage{amsmath}
\usepackage{needspace}
\usepackage{etoolbox}
\renewcommand{\bibnumfmt}[1]{[#1]}
\patchcmd{\thebibliography}{\advance\leftmargin\labelsep}{%
  \setlength{\itemindent}{0pt}%
  \settowidth{\labelwidth}{\bibnumfmt{99}}%
  \setlength{\labelsep}{0.5em}%
  \setlength{\leftmargin}{\dimexpr\labelwidth+\labelsep\relax}%
}{}{\PackageError{manuscript}{Could not configure numbered bibliography}{}}
\newcommand{\SourceA}{A0620$-$00}
\newcommand{\XTE}{XTE J1118$+$480}
\newcommand{\Nova}{Nova Muscae 1991}
\newcommand{\punit}{\mathrm{ms\,yr^{-1}}}
\newcommand{\runit}{\mathrm{g\,cm^{-3}}}
\newcommand{\rreq}{\rho_{\mathrm{req}}}
\newcommand{\dfr}{\dot P_{\mathrm{DF}}}
\newcommand{\gw}{\dot P_{\mathrm{GW}}}

\newcommand{\XTEInflationDensityInterval}{[2.88,44.89]}
\newcommand{\FixedScaleFactors}{0.18684,0.31860,2.70092}
\newcommand{\BaselineScaleMedians}{0.32,0.33,2.72}
\newcommand{\InflationScaleMedians}{1.39,1.27,2.72}
\newcommand{\NumARho}{0.76}

\newcommand{\NumXRho}{15.90}
\newcommand{\NumXLow}{5.87}
\newcommand{\NumXHigh}{44.06}
\newcommand{\NumNRho}{12.70}
\newcommand{\NumNLow}{-5.14}
\newcommand{\NumNHigh}{30.68}
\shorttitle{Timing errors and local drag densities}
\shortauthors{Xie \& Wang}
\begin{document}
\title{Timing Error Calibration and Local Density Requirements for Dynamical Friction in Black Hole X-Ray Binaries}
\correspondingauthor{Bo Wang}

\author{Haoyi Xie}
\affiliation{School of Physics, Ningxia University, Yinchuan 750021, China}

\author{Bo Wang}
\affiliation{School of Physics, Ningxia University, Yinchuan 750021, China}
\email{bwang@nxu.edu.cn}

\begin{abstract}
The reported orbital decay of A0620$-$00, XTE J1118$+$480, and Nova Muscae 1991 has motivated dense dark matter spikes as a source of dynamical friction. We use their historical conjunction timings to determine how uncertainty in the timing errors affects the collisionless background density required to supply the residual decay after gravitational radiation. We compare the published timing errors, fixed residual rescaling, and marginalization over the error scale. The scale applies to all timings for A0620$-$00 and Nova Muscae 1991 and to the last five for XTE J1118$+$480, following the timing studies. With a log-uniform prior on $[0.2,5]$, the median local density requirements are $\NumARho$, $\NumXRho$, and $\NumNRho$ in units of $10^{-12}\,\runit$. The central 95\% interval crosses zero for Nova Muscae. Restricting the scale to $[1,5]$ also gives an interval that crosses zero for A0620$-$00. At a specified density slope, the timing information determines a required amplitude for comparison with formation models. Under the adopted halo matching, an $r^{-3/2}$ cusp supplies substantially less than the median drag requirement, whereas an undepleted $r^{-7/3}$ spike supplies more. A shallow profile with a free normalization requires an outer break to preserve a black-hole-dominated potential. These results connect timing calibration to explicit local requirements for static dynamical-friction models.
\end{abstract}

\section{Introduction}

The best-fitting orbital period decay rates reported for several black hole low-mass X-ray binaries exceed predictions from gravitational radiation alone \citep{Gonzalez2014,Gonzalez2017}. \citet{ChanLee2023} used the measured orbital period decay rates of \SourceA{} and \XTE{} to infer the densities required by static dynamical friction and converted them to spike slopes by matching the spike to a Galactic dark matter halo. \citet{Scarcella2026} included \Nova{} and showed that the orbiting companion can rapidly deplete the dark matter near its orbit. Their simulations imply that higher initial densities are needed to sustain the drag.

The relation between an observed orbital period decay rate and a spike slope depends on how the spike is normalized and on the distribution of particle velocities. A nearly circular orbit probes the drag close to one radius. In that limit, two profiles of different slope can yield the same decay rate if their amplitudes are adjusted. An external normalization or an observable sensitive to additional radii is needed to distinguish them. This distinction is especially relevant in the present binaries, for which the Galactic background density and local spike formation involve very different spatial scales.

The timing analyses already recognized that the uncertainties in the conjunction times may need empirical rescaling \citep{Gonzalez2014,Gonzalez2017}. Fixing a residual-calibrated multiplier treats its inferred value as known. Marginalizing over its posterior instead propagates calibration uncertainty, following standard Bayesian nuisance-parameter methods \citep{Gregory2005,Hogg2010}. We apply this integration to the local drag requirement and examine how calibration uncertainty changes comparisons with specified density profiles.

We first infer the density required of a collisionless background near each companion orbit. We then ask what the corresponding profiles would require if their slopes were specified by different models. We compare those requirements with a halo-matched profile family and with an independent estimate for cold accretion onto primordial black holes. A calculation of the velocity distribution in a Kepler potential quantifies how much the static density requirement changes when the drag law responds differently to shallow and steep profiles.

\section{Conjunction timing and error calibration}
\label{sec:timing}

We fit the donor inferior-conjunction epochs used by \citet{Gonzalez2014,Gonzalez2017}. Appendix~\ref{app:data} lists the cycle numbers $N$, epochs $T_N$, and adopted uncertainties $\sigma_N$. All input dates use the numerical origin HJD$-2440000$, with the constant offset of the original \XTE{} table converted accordingly.

We fit the quadratic ephemeris used by \citet{Gonzalez2014,Gonzalez2017},
\begin{equation}
T(N)=T_0+P_0N+BN^2,\qquad B=\tfrac12 P_0\dot P.
\label{eq:ephem}
\end{equation}
Here $\dot P=dP/dt$ is the orbital period derivative, with $\dot P<0$ indicating orbital period decay. The fit is linear in $\boldsymbol\theta=(T_0,P_0,B)$. We assume independent Gaussian residuals and write the effective error of each epoch as $s_N$. The log likelihood is
\begin{align}
\ln\mathcal L(\boldsymbol\theta,f)={}&-\frac12\sum_N
\frac{[T_N-T(N)]^2}{s_N^2}
-\sum_N\ln(\sqrt{2\pi}\,s_N).
\label{eq:timing_likelihood}
\end{align}
The quoted-error fit uses $s_N=\sigma_N$ for every record. For the rescaled fits, we follow the grouping choices of \citet{Gonzalez2014,Gonzalez2017}. We set $s_N=f\sigma_N$ for all timings of \SourceA{} and \Nova{} and for the final five of \XTE{}. The first three \XTE{} uncertainties stay at their quoted values. All fits use the full set of epochs for each binary.

For the fixed rescaling, we fit a quadratic ephemeris to the $m$ timings whose errors are to be rescaled and compute
\begin{equation}
\widehat f_{\rm scat}=\sqrt{\frac{\chi^2_{\rm sub,min}}{m-3}},
\label{eq:scatter}
\end{equation}
where $\chi^2_{\rm sub,min}$ is the minimum from that subset with quoted errors. We then refit using the scaled errors. In source order the factors are $(\FixedScaleFactors)$.

For marginalization, we use a log-uniform prior $p(f)\propto1/f$ on $[0.2,5]$ and also consider $[1,5]$, which allows only increases in the selected uncertainties. With broad flat priors on the ephemeris coefficients, integrating the likelihood gives
\begin{equation}
p(f\mid T)\propto
\frac{p(f)\exp[-\chi^2_{\min}(f)/2]}
{\sqrt{\det D(f)\,\det[X^{\mathsf T}D(f)^{-1}X]}} ,
\label{eq:f_posterior}
\end{equation}
where $X=[1,N_i,N_i^2]_{i=1}^{n}$ is the design matrix with one row per timing and $D(f)=\operatorname{diag}(s_N^2)$. Here $\chi^2_{\min}(f)$ comes from fitting all epochs at that scale. When all uncertainties share the same multiplier, the determinant factor reduces to $f^{-(n-3)}$ up to a constant, where $n$ is the number of timings. We integrate over $\ln f$ on a 2501-point grid. Refining to 5001 points changes the checked quantiles by less than $10^{-5}$ for $f$ and $10^{-5}\,\punit$ for $\dot P$. We compute the $\dot P$ quantiles from the resulting Gaussian mixture for $(P_0,B)$ and draw the two coefficients jointly for the density analysis.

In source order, the posterior medians of $f$ are $(\BaselineScaleMedians)$ under $[0.2,5]$ and $(\InflationScaleMedians)$ under $[1,5]$. As shown in Table~\ref{tab:timing}, the effect of timing-error calibration on the period derivative varies across the binaries. The marginalized central 95\% interval stays below zero for \XTE{} under both priors. For \SourceA{}, the interval stays below zero with the $[0.2,5]$ prior and crosses zero with $[1,5]$. For \Nova{}, both intervals cross zero. Appendix~\ref{app:priors} compares the scale posterior under additional priors for all three systems.

% BEGIN timing_summary
\floattable
\begin{deluxetable*}{lcccc}
\tablecaption{Orbital period derivatives in $\punit$. Fixed-scale fits give best fits and $1\sigma$ errors. Marginalized fits give posterior medians with central 68\% credible intervals. The scale applies to all timings for \SourceA{} and \Nova{} and to the last five for \XTE{}. Both priors are log-uniform.\label{tab:timing}}
\tablehead{\colhead{System}&\colhead{Quoted errors}&\colhead{Residual-calibrated}&\colhead{Marginalized $[0.2,5]$}&\colhead{Marginalized $[1,5]$}}
\startdata
\SourceA{} & $-0.601\pm0.444$ & $-0.601\pm0.083$ & $-0.601^{+0.158}_{-0.158}$ & $-0.601^{+0.676}_{-0.676}$ \\
\XTE{} & $-1.819\pm0.650$ & $-1.885\pm0.563$ & $-1.885^{+0.571}_{-0.567}$ & $-1.809^{+0.719}_{-0.716}$ \\
\Nova{} & $-20.825\pm4.704$ & $-20.825\pm12.706$ & $-20.825^{+12.674}_{-12.674}$ & $-20.825^{+12.683}_{-12.683}$ \\
\enddata
\end{deluxetable*}
% END timing_summary

\Needspace{9\baselineskip}
\section{Local density requirements}
\label{sec:local}

\subsection{A reference drag density}

Table~\ref{tab:binary_params} lists the inputs from spectroscopy and light-curve modeling. The radial-velocity semiamplitude $K_2$ measures the donor's projected orbital motion. The inclination $i$ is the angle between the orbital angular momentum and the line of sight. For a circular orbit, these give the donor's speed about the binary barycenter, $v=K_2/\sin i$. The mass ratio $q=M_2/M_{\rm BH}$ then sets the relation between the two masses. Together with $P_0$, the mass function and Kepler's law give the black hole mass and binary separation:
\begin{align}
M_{\rm BH}&=\frac{P_0v^3(1+q)^2}{2\pi G},\\
a&=\left[G M_{\rm BH}(1+q)\left(\frac{P_0}{2\pi}\right)^2\right]^{1/3}.
\end{align}
The derived masses and orbit set the circular quadrupole contribution $\gw$ \citep{Peters1964}, and the parameters also enter the drag coefficient $A_0$. The reference conversion adopts the static drag coefficient of \citet{ChanLee2023}, based on the collisionless dynamical-friction treatment of \citet{Chandrasekhar1943},
\begin{align}
\dfr&=-A_0\rho(a),\\
A_0&=\frac{12\pi q GP_0a\ln\Lambda}{(1+q)^2v},
\qquad \ln\Lambda=-\tfrac12\ln q .
\label{eq:coeff}
\end{align}
The coefficient is written for $\dot P$ in time per unit time. Assigning the residual after gravitational radiation to dynamical friction in a collisionless background gives the signed density requirement at the companion orbit:
\begin{equation}
\rreq(a)=\frac{\gw-\dot P_{\rm obs}}{A_0}.
\label{eq:required}
\end{equation}
We retain signed draws to show whether the residual crosses zero. Negative values occur when the inferred $\dot P_{\rm obs}$ is greater than $\gw$.

\begin{table*}[!t]
\centering
\caption{Adopted binary parameters.\label{tab:binary_params}}
\begin{tabular}{lccc}
\hline\hline
System & $K_2$ ($\mathrm{km\,s^{-1}}$) & $q=M_2/M_{\rm BH}$ & $i$ (deg)\\
\hline
\SourceA{} & $435.4\pm0.5$\,\citep{Neilsen2008} & $0.060\pm0.004$\,\citep{Neilsen2008}
& $54.1\pm1.1$\,\citep{vanGrunsven2017} \\
\XTE{} & $708.8\pm1.4$\,\citep{Gonzalez2008} & $0.024\pm0.009$\,\citep{Calvelo2009}
& $73.5\pm5.5$\,\citep{Khargharia2013} \\
\Nova{} & $406.8\pm2.7$\,\citep{Wu2015} & $0.079\pm0.007$\,\citep{Wu2015}
& $43.2^{+2.1}_{-2.7}$\,\citep{Wu2016} \\
\hline
\end{tabular}
\end{table*}

We propagate the timing and binary-parameter uncertainties with 180000 Monte Carlo draws for each source and timing prescription. Each draw combines a joint timing sample of $(P_0,B)$ with independent samples of $(K_2,q,i)$ from the constraints in Table~\ref{tab:binary_params}. We compute $v$, $M_{\rm BH}$, $M_2$, $a$, $\gw$, and $A_0$ for that draw and evaluate Equation~(\ref{eq:required}). For \XTE{}, we use the midpoint and half-width of the $68^\circ$--$79^\circ$ inclination range \citep{Khargharia2013,Gonzalez2014}. We use Gaussian draws for symmetric errors and set $x=x_0+\sigma_-z$ for $z<0$ and $x=x_0+\sigma_+z$ for $z\ge0$ for asymmetric errors $(\sigma_-,\sigma_+)$, with $z$ drawn from a standard normal distribution. We retain $K_2>0$, $0<q<1$, and $0<i<90^\circ$. The 16th--84th and 2.5th--97.5th percentiles give the central 68\% and 95\% intervals.

% BEGIN density_results
\begin{table}[!ht]
\centering
\caption{Local density requirements in $10^{-12}\,\runit$ after marginalizing the timing-error scale with a log-uniform prior on $[0.2,5]$. The separation $a$ is the median.\label{tab:local}}
\small
\begin{tabular}{@{}lccc@{}}
\hline\hline
\colhead{System}&\colhead{$a$ ($10^{-7}$ pc)}&\colhead{Median}&\colhead{95\% interval} \\
\hline
\SourceA{} & $0.820$ & $0.76$ & $[0.17,1.35]$ \\
\XTE{} & $0.574$ & $15.90$ & $[5.87,44.06]$ \\
\Nova{} & $1.237$ & $12.70$ & $[-5.14,30.68]$ \\
\hline
\end{tabular}
\end{table}
% END density_results

\begin{figure*}
\centering
\includegraphics[width=.98\textwidth]{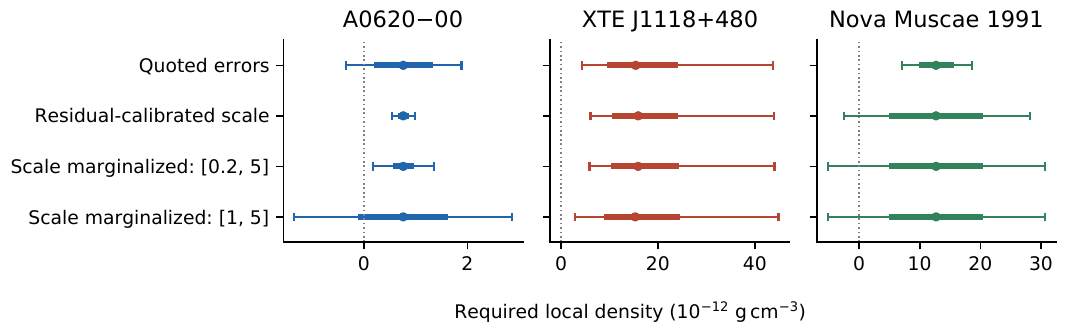}
\caption{Local density requirements under four error prescriptions using the same adopted epochs. Points are medians, thick bars are central 68\% intervals, and thin bars are central 95\% intervals. Quoted errors fix $f=1$, residual calibration uses Equation~(\ref{eq:scatter}), and the final two rows marginalize the scale with the displayed log-uniform priors. The scaled records for each binary are specified in Section~\ref{sec:timing}. The dotted line marks zero residual drag.}
\label{fig:timing}
\end{figure*}

As shown in Figure~\ref{fig:timing}, the timing-error prescription changes the widths of the density intervals and can shift their lower endpoints across zero. Table~\ref{tab:local} gives the inferred densities under the baseline log-uniform prior for the error scale $f$ on $[0.2,5]$. For \SourceA{}, the quoted-error density interval crosses zero, while the baseline marginalized interval is positive. Its small quoted-error statistic favors reduced errors under the baseline prior. The increase-only prior gives an interval crossing zero. For \XTE{}, the central 95\% density interval is $[\NumXLow,\NumXHigh]\times10^{-12}\,\runit$ with the baseline prior and $\XTEInflationDensityInterval\times10^{-12}\,\runit$ with the increase-only prior. Both intervals lie above zero. For \Nova{}, the five adopted records leave two residual degrees of freedom. The baseline density interval is $[\NumNLow,\NumNHigh]\times10^{-12}\,\runit$. Its width reflects the limited information about the error scale.

\subsection{Orbital density and the velocity distribution}

\begin{figure*}
\centering
\includegraphics[width=.98\textwidth]{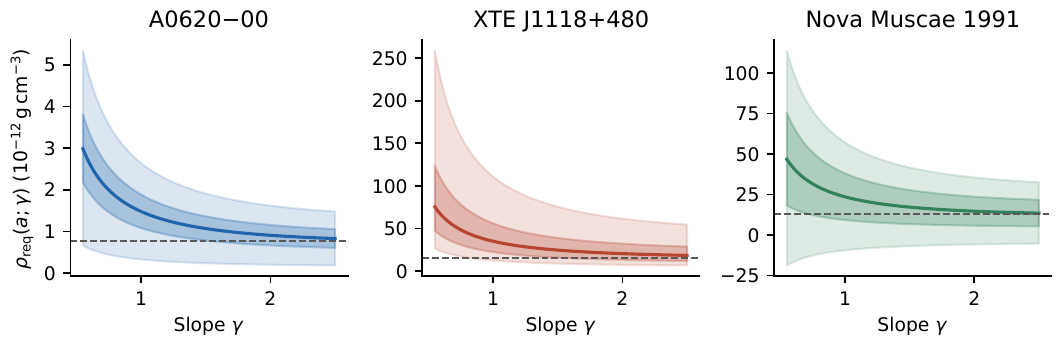}
\caption{Background density required at each companion orbit as a function of the specified cusp slope. The solid curves show medians, with darker and lighter bands for the central 68\% and 95\% intervals. The horizontal dashed line shows the slope-independent median for the reference coefficient $A_0$. Both calculations marginalize the timing-error scale on $[0.2,5]$.}
\label{fig:orbit_response}
\end{figure*}

We normalize each power law at its companion orbit, $\rho(r)=\rho(a)(r/a)^{-\gamma}$. At $r=a$, the radial factor is unity for every $\gamma$. For the fixed reference coefficient $A_0$, Equation~(\ref{eq:required}) therefore gives a slope-independent density requirement. The horizontal dashed lines in Figure~\ref{fig:orbit_response} show its median for each binary.

The speed distribution changes the drag per unit density. Following \citet{Dosopoulou2024}, we include particles moving more slowly and more rapidly than the companion in a static, isotropic Kepler cusp. The dimensionless response $\mathcal V_\gamma$ multiplies $A_0$ and gives the required orbital density
\begin{equation}
\rreq(a;\gamma)=\frac{\rreq(a)}{\mathcal V_\gamma}.
\label{eq:orbit_response}
\end{equation}
For each binary and each fixed $\gamma$, we take the median of the velocity response $\mathcal V_\gamma$ over the sampled binary parameters. Across the three binaries, these medians range from $0.21$ to $0.27$ at $\gamma=0.55$ and from $0.85$ to $0.95$ at $\gamma=2.5$. As $\gamma$ increases between these values, the median orbital density required to supply the same residual decay decreases by a factor of about $3.5$--$4.1$, depending on the binary. Appendix~\ref{app:velocity} gives the response integral and its slope dependence.

\section{Can specific density profiles supply the drag?}
\label{sec:models}

\subsection{Radial extent and cold-accretion benchmark}
\label{sec:extent}

Extending a cusp at the density required by timing gives an enclosed background mass
\begin{equation}
M(<r)=
\frac{4\pi\rho(a)a^\gamma}{3-\gamma}
\left(r^{3-\gamma}-r_{\rm cut}^{3-\gamma}\right)
\label{eq:mass}
\end{equation}
for $r>r_{\rm cut}=4GM_{\rm BH}/c^2$ and $0\le\gamma<3$. Well outside the cutoff, the mass grows as $r^{3-\gamma}$, so shallower slopes accumulate mass more rapidly as the profile extends outward.

Across the four benchmark slopes, the enclosed mass at the companion orbit is small enough for the orbit to remain nearly Keplerian. Among positive-density draws, the median $M(<a)/M_{\rm BH}$ stays below $7\times10^{-10}$ in each binary. For the shallow benchmark $\gamma=1/2$, we adopt the reference density in Equation~(\ref{eq:required}). For $\gamma=3/2$, $9/4$, and $7/3$, we use the density corrected for the velocity response in Equation~(\ref{eq:orbit_response}).

The radius $r_{\rm eq}$ defined by $M(<r_{\rm eq})=M_{\rm BH}$ marks where cusp self-gravity becomes comparable to that of the black hole if the power law continues outward. For the $\gamma=1/2$ benchmark, its median values are $2.64\times10^{-3}$, $9.35\times10^{-4}$, and $1.01\times10^{-3}$ pc, about $3.2\times10^4$, $1.6\times10^4$, and $8.1\times10^3$ times the respective orbital separations.

Cold cosmological accretion onto a primordial black hole sets an independent normalization for a $\gamma=9/4$ profile. Adapting Equation (12) of \citet{Adamek2019}, we write the initial density at the orbit as
\begin{equation}
\rho_{\rm PBH,ini}(a)\simeq
\bar\rho_{\rm DM,eq}\left(\frac{2GM_{\rm BH}t_{\rm eq}^{2}}{a^3}\right)^{3/4},
\label{eq:pbh_accretion}
\end{equation}
where $t_{\rm eq}$ is the age at matter--radiation equality and $\bar\rho_{\rm DM,eq}=3H_0^2\Omega_{\rm DM}(1+z_{\rm eq})^3/(8\pi G)$ is the mean cosmological dark matter density at equality. We adopt $t_{\rm eq}=5.1\times10^4$ yr, $z_{\rm eq}=3400$, $H_0=67.4~\mathrm{km\,s^{-1}\,Mpc^{-1}}$, and $\Omega_{\rm DM}=0.265$ \citep{Planck2020}. At this slope and velocity response, the required densities lie about five to six orders of magnitude below the cold-accretion prediction. The median initial orbital densities are $9.9\times10^{-7}$, $2.7\times10^{-6}$, and $6.3\times10^{-7}~\runit$. Among positive-drag draws, the median ratios of required to initial density are $8.8\times10^{-7}$, $7.3\times10^{-6}$, and $2.3\times10^{-5}$ in source order.

\subsection{Comparison with a Galactic dark matter halo}
\label{sec:halo}

We adopt a Milky Way NFW halo \citep{NFW1997} with a scale radius of $20$ kpc, a Solar Galactocentric radius of $8.2$ kpc \citep{McMillan2017}, and a Solar dark matter density of $0.33\pm0.03~\mathrm{GeV}\,c^{-2}\,\mathrm{cm}^{-3}$ \citep{Ablimit2020,ChanLee2023}. The adopted heliocentric distances are $1.06\pm0.12$, $1.70\pm0.10$, and $4.95^{+0.69}_{-0.65}$ kpc for \SourceA{}, \XTE{}, and \Nova{}, respectively \citep{ChanLee2023,Wu2016}. At the three binaries, the median Galactic background densities are $0.278$, $0.281$, and $0.372~\mathrm{GeV}\,c^{-2}\,\mathrm{cm}^{-3}$.

\begin{figure}[!t]
\centering
\includegraphics[width=.92\columnwidth]{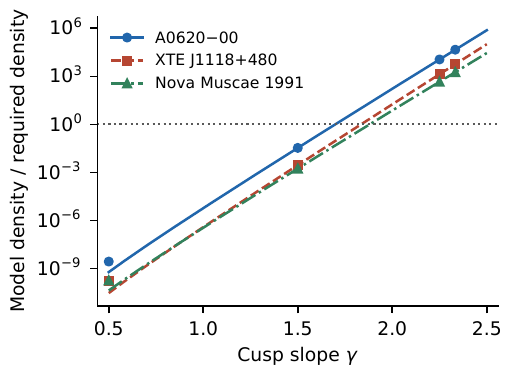}
\caption{Median ratios of halo-matched dark matter density to required density for positive residuals. Curves use the full velocity response at each slope down to $\gamma=0.5001$. Markers identify selected slopes. At $\gamma=1/2$ the point uses the reference drag coefficient because the isotropic speed distribution requires $\gamma>1/2$ (Appendix~\ref{app:velocity}). The horizontal line denotes equality.}
\label{fig:models}
\end{figure}

Following \citet{ChanLee2023}, we set $r_{\rm sp}=0.2r_i$ and require $M_{\rm DM}(<r_i)=2M_{\rm BH}$. Integrating the spike and the constant-density shell out to $r_i$ yields:
\begin{equation}
\frac{2M_{\rm BH}}{4\pi\rho_{\rm bg}r_{\rm sp}^{3}}
=\frac{1-(r_{\rm cut}/r_{\rm sp})^{3-\gamma}}{3-\gamma}
+\frac{(r_i/r_{\rm sp})^3-1}{3}.
\label{eq:massmatching}
\end{equation}
We solve Equation~(\ref{eq:massmatching}) for each mass, background density, and slope. The model dark matter density at the orbit is $\rho_{\rm bg}(a/r_{\rm sp})^{-\gamma}$. The companion orbits lie roughly seven orders of magnitude inside $r_{\rm sp}$, so increasing $\gamma$ strongly raises the model orbital density. The ratio of the model dark matter density to the required density rises with $\gamma$ for all three systems. Figure~\ref{fig:models} shows the slope dependence and marks selected halo-matched profiles. Using the same velocity response for the model and the requirement, this density ratio also measures the predicted dark matter drag in units of the residual decay. The positive-residual median curves cross unity at $\gamma\simeq1.70$, $1.83$, and $1.88$. The first two are close to the $1.71$ and $1.85$ of \citet{ChanLee2023}.

We apply this matching to a shallow profile with $\gamma=1/2$ \citep{Ullio2001,Shapiro2016}, a $\gamma=3/2$ cusp associated with heating by a relaxed nuclear stellar population \citep{Gnedin2004,Merritt2004}, and the $\gamma=7/3$ spike produced by adiabatic growth of a black hole in an initial $r^{-1}$ cusp \citep{Gondolo1999}. The halo-matched $\gamma=1/2$ profiles give orbital densities of order $10^{-21}~\runit$ and supply at most about $3\times10^{-9}$ of the residual at the median. The $\gamma=3/2$ cusps supply $3.4\%$, $0.29\%$, and $0.17\%$ of the residual in source order. The undepleted $\gamma=7/3$ spikes give drag about $4.6\times10^4$, $5.8\times10^3$, and $1.8\times10^3$ times the residual. The reciprocals give the factors by which the halo-matched amplitudes must change to supply the residual.

\section{Discussion and conclusions}
\label{sec:discussion}

Among the three binaries, \XTE{} shows the clearest residual decay after gravitational radiation. With the reference drag law, its required density has a median of $\NumXRho\times10^{-12}\,\runit$ and a central 95\% interval of $[\NumXLow,\NumXHigh]\times10^{-12}\,\runit$ for the $[0.2,5]$ scale prior. The interval remains positive with the increase-only prior, at $\XTEInflationDensityInterval\times10^{-12}\,\runit$. The interval for \SourceA{} excludes zero with the baseline prior and crosses zero with the increase-only prior. Both intervals for \Nova{} cross zero.

If the residual decay is supplied by a collisionless cusp, timing constrains the product $\rho(a)\mathcal V_\gamma$. In the isotropic Kepler model, steeper cusps give a stronger velocity response per unit density. Across $0.55\le\gamma\le2.5$, this lowers the median density requirement by factors of $3.5$--$4.1$ as the slope increases (Figure~\ref{fig:orbit_response}). For example, at $\gamma=3/2$ the full response gives \XTE{} a median required density of $2.47\times10^{-11}\,\runit$. A relation between slope and density normalization is needed to convert the measured drag to a slope.

Among positive-density draws, the median cusp mass inside the companion orbit is below $7\times10^{-10}M_{\rm BH}$ for all four benchmark slopes. A dense cusp can therefore drive secular drag while making a negligible contribution to the gravitational field at the orbit. For $\gamma=1/2$, extending the same power law gives equal cusp and black hole masses at $(0.9$--$2.6)\times10^{-3}$ pc across the three systems. This is the scale where self-gravity becomes important for the shallow extrapolation.

The halo-matched benchmarks show how strongly the predicted decay depends on the normalization supplied by a formation model. For \XTE{}, the $\gamma=3/2$ benchmark supplies about $0.29\%$ of the residual, and the undepleted $7/3$ benchmark supplies about $5.8\times10^3$ times the residual. The halo-matched median curve reaches the required drag at $\gamma\simeq1.83$, close to the $1.85$ of \citet{ChanLee2023} for the same system. The independent cold-accretion benchmark at $\gamma=9/4$ gives initial densities about five to six orders of magnitude above the present requirements across the three binaries. This separation between initial and present densities is relevant to evolved spikes, whose density can change through stellar scattering, capture, and companion-driven depletion.

\begin{acknowledgments}
B.~W. acknowledges support from the National Natural Science Foundation of China under Grant No.~12505124.

OpenAI Codex assisted with drafting and editing the manuscript, finding references, developing analysis and plotting scripts, and carrying out numerical checks. The authors take full responsibility for the content of this work.
\end{acknowledgments}

\bibliographystyle{unsrtnat}
\bibliography{references}

\clearpage
\restartappendixnumbering
\appendix
\renewcommand*{\theHtable}{appendix.\thesection.\arabic{table}}
\renewcommand*{\theHfigure}{appendix.\thesection.\arabic{figure}}
\section{Timing inputs}
\label{app:data}
\begingroup
\setlength{\intextsep}{5pt}

Table~\ref{tab:epoch_provenance} lists the adopted epochs and their sources. The timing sets comprise five epochs from 1985--2006 for \SourceA{}, eight from 2000--2012 for \XTE{}, and five from 1992--2013 for \Nova{}. The first two \SourceA{} entries use the phase conversion of \citet{Gonzalez2014}. The \XTE{} epochs are shifted to the common origin, and $N=904$ is photometric. At $N=6950$ the adopted compilation gives HJD $2453049.93347$ \citep{Gonzalez2014}, while the source gives $2453049.93346$ with the same uncertainty \citep{Gonzalez2008}.

The \Nova{} compilation reports inferior-conjunction epochs \citep{Gonzalez2017}. We recover its three phase-converted timings as $T_{\max}-P/4$ from the original spectroscopic epochs and periods \citep{Remillard1992,Orosz1996,Wu2015}. The two $N=0$ estimates use partially overlapping spectra. The $N=2536$ entry is already a conjunction epoch \citep{Casares1997}. We adopt the total error of $0.00062$ d for $N=14404$ \citep{Wu2015} and the final fixed-period estimate for $N=17753$ \citep{Gonzalez2017}.

% BEGIN epoch_provenance
\begin{table}[!ht]
\centering
\caption{Adopted donor inferior-conjunction epochs shown to the precision of the published compilations.\label{tab:epoch_provenance}}
\small
\begin{tabular}{@{}lrlll@{}}
\hline\hline
\colhead{System}&\colhead{$N$}&\colhead{HJD$-2440000$ (d)}&\colhead{$\sigma_N$ (d)}&\colhead{Source} \\
\hline
\SourceA{} & 0 & $6082.6673$ & $0.0008$ & \citep{McClintockRemillard1986,Gonzalez2014} \\
 & 6764 & $8267.5347$ & $0.0002$ & \citep{Johannsen2009,Gonzalez2014} \\
 & 17957 & $11883.0313$ & $0.0002$ & \citep{GonzalezCasares2010} \\
 & 20321 & $12646.6365$ & $0.0005$ & \citep{Shahbaz2004} \\
 & 24773 & $14084.69485$ & $0.00005$ & \citep{Neilsen2008} \\
\XTE{} & 0 & $11868.8916$ & $0.0004$ & \citep{Wagner2001} \\
 & 66 & $11880.1086$ & $0.0004$ & \citep{Torres2004} \\
 & 904 & $12022.5122$ & $0.0004$ & \citep{Zurita2002} \\
 & 6950 & $13049.93347$ & $0.00007$ & \citep{Gonzalez2008} \\
 & 21772 & $15568.6936$ & $0.0003$ & \citep{Gonzalez2012} \\
 & 21960 & $15600.6413$ & $0.0002$ & \citep{Gonzalez2012} \\
 & 22407 & $15676.6017$ & $0.0002$ & \citep{Gonzalez2012} \\
 & 23949 & $15938.6395$ & $0.0005$ & \citep{Gonzalez2014} \\
\Nova{} & 0 & $8715.5875$ & $0.0029$ & \citep{Remillard1992} \\
 & 0 & $8715.5888$ & $0.0012$ & \citep{Orosz1996} \\
 & 2536 & $9812.6692$ & $0.0010$ & \citep{Casares1997} \\
 & 14404 & $14946.7946$ & $0.00062$ & \citep{Wu2015} \\
 & 17753 & $16395.5650$ & $0.0025$ & \citep{Gonzalez2017} \\
\hline
\end{tabular}
\end{table}
% END epoch_provenance

\endgroup

\clearpage
\section{Scale posteriors and prior sensitivity}
\label{app:priors}

\begin{figure}[!ht]
\centering
\includegraphics[width=.98\textwidth]{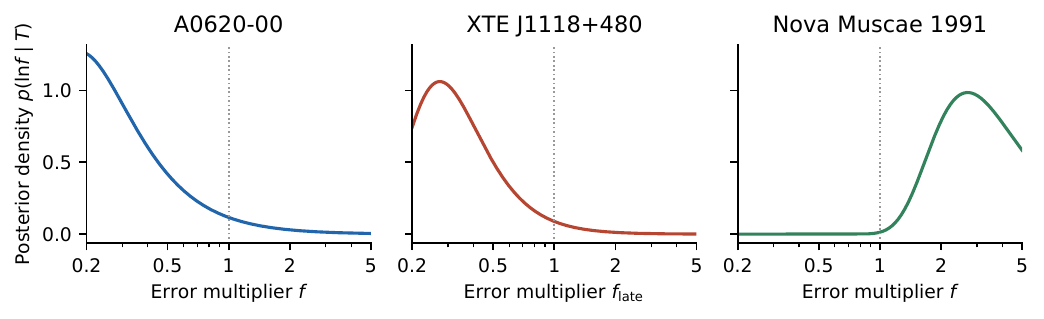}
\caption{Posterior densities with respect to $d\ln f$ for the baseline log-uniform scale prior. For \XTE{}, the scale applies to the last five timings.}
\label{fig:scales}
\end{figure}

Figure~\ref{fig:scales} shows the scale posteriors under the baseline prior.

Table~\ref{tab:priors} compares prior measures and bounds. A uniform prior on $f$ weights large scales more heavily than a log-uniform prior on the same interval. For \SourceA{}, it gives a density interval crossing zero. An increase-only scale prior does so as well. The wider log-uniform interval includes its residual calibration below $0.2$ and gives a positive interval. The density intervals for \XTE{} stay above zero under all tested priors. For \Nova{}, the $[0.5,2]$ prior excludes the larger scales favored under the baseline prior and gives a density interval above zero.

% BEGIN prior_sensitivity
\begin{deluxetable}{llcc}[!ht]
\tablecaption{Prior comparison for the three binaries. In \XTE{}, the scale applies to the last five timings. Densities are in $10^{-12}\,\runit$.\label{tab:priors}}
\tablehead{\colhead{System}&\colhead{Scale prior}&\colhead{$f$ (median and 68\% interval)}&\colhead{Density central 95\% interval}}
\startdata
\SourceA{} & Log-uniform $[0.2,5]$ & $0.32^{+0.28}_{-0.09}$ & $[0.17,1.35]$ \\
\SourceA{} & Log-uniform $[0.5,2]$ & $0.70^{+0.41}_{-0.15}$ & $[-0.24,1.77]$ \\
\SourceA{} & Log-uniform $[1,5]$ & $1.39^{+0.89}_{-0.30}$ & $[-1.34,2.86]$ \\
\SourceA{} & Uniform $[0.2,5]$ & $0.47^{+0.80}_{-0.21}$ & $[-0.54,2.04]$ \\
\SourceA{} & Log-uniform $[0.05,10]$ & $0.22^{+0.22}_{-0.09}$ & $[0.31,1.22]$ \\
\XTE{} & Log-uniform $[0.2,5]$ & $0.33^{+0.22}_{-0.09}$ & $[5.87,44.06]$ \\
\XTE{} & Log-uniform $[0.5,2]$ & $0.65^{+0.30}_{-0.11}$ & $[4.88,43.60]$ \\
\XTE{} & Log-uniform $[1,5]$ & $1.27^{+0.58}_{-0.21}$ & $[2.88,44.89]$ \\
\XTE{} & Uniform $[0.2,5]$ & $0.42^{+0.40}_{-0.15}$ & $[5.29,44.07]$ \\
\XTE{} & Log-uniform $[0.05,10]$ & $0.31^{+0.21}_{-0.10}$ & $[6.06,44.29]$ \\
\Nova{} & Log-uniform $[0.2,5]$ & $2.72^{+1.23}_{-0.87}$ & $[-5.14,30.68]$ \\
\Nova{} & Log-uniform $[0.5,2]$ & $1.70^{+0.21}_{-0.29}$ & $[3.13,22.50]$ \\
\Nova{} & Log-uniform $[1,5]$ & $2.72^{+1.23}_{-0.87}$ & $[-5.15,30.69]$ \\
\Nova{} & Uniform $[0.2,5]$ & $3.13^{+1.16}_{-1.01}$ & $[-6.87,32.40]$ \\
\Nova{} & Log-uniform $[0.05,10]$ & $3.09^{+2.35}_{-1.13}$ & $[-12.07,37.47]$ \\
\enddata
\end{deluxetable}
% END prior_sensitivity

\Needspace{6\baselineskip}
\section{Velocity response in an isotropic Kepler cusp}
\label{app:velocity}

The reference coefficient in Equation~(\ref{eq:coeff}) sets the dimensionless velocity factor to unity. To examine sensitivity to the velocity distribution, we use an isotropic power-law cusp in a Kepler potential $\psi=GM_{\rm BH}/a$. For $\gamma>1/2$, its bound distribution function is proportional to $\mathcal E^{\gamma-3/2}$, where $\mathcal E=\psi-u^2/2$ and $u$ is the speed of a field particle \citep{Dosopoulou2024}. At fixed $a$ the normalized speed variable $t=u^2/(2\psi)$ has a beta density $p_\gamma(t)$ with shape parameters $3/2$ and $\gamma-1/2$. If $x=v^2/(2\psi)$, the slow-particle fraction is $I_x(3/2,\gamma-1/2)$, with $I_x$ the regularized incomplete beta function. We also include the fast-particle contribution from equations (4)--(7) of \citet{Dosopoulou2024}. The resulting factor multiplying $A_0$ is
\begin{align}
\mathcal V_\gamma(x)={}&I_x(3/2,\gamma-1/2)\nonumber\\
&+\frac{1}{\ln\Lambda}\int_x^1 p_\gamma(t)
\left[\ln\frac{\sqrt t+\sqrt x}{\sqrt t-\sqrt x}
-2\sqrt{\frac{x}{t}}\right]\,dt.
\label{eq:response}
\end{align}
As $t$ approaches unity (the local escape speed), the speed density scales as $(1-t)^{\gamma-3/2}$. Its integral is finite only for $\gamma>1/2$. At $\gamma=1/2$, the normalization integral diverges logarithmically. We use the reference drag coefficient for the $\gamma=1/2$ benchmarks in Section~\ref{sec:models}.

\begin{figure}[!ht]
\centering
\includegraphics[width=.92\textwidth]{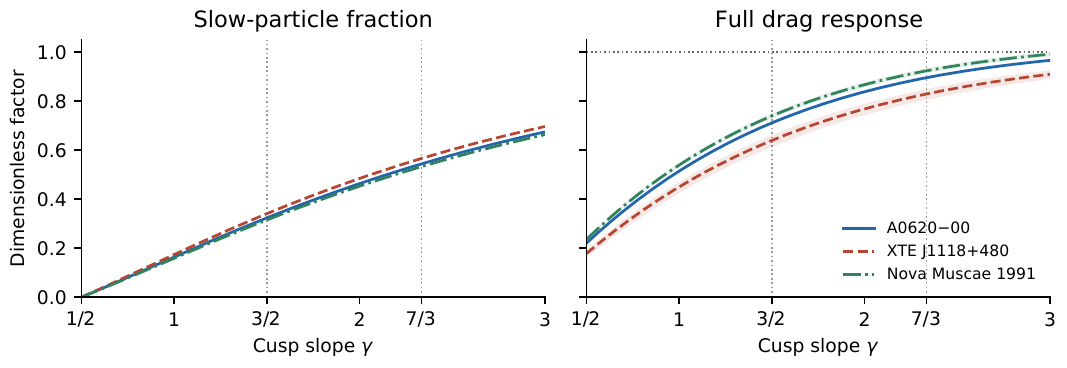}
\caption{Velocity factors at each binary's orbit in the isotropic Kepler model. The left panel shows the median fraction of dark matter particles moving more slowly than the companion. The right panel shows the median total response $\mathcal V_\gamma$ and its central 68\% interval from binary-parameter uncertainties. Vertical markers indicate $\gamma=3/2$ and $7/3$. The horizontal line marks the reference drag coefficient $A_0$.}
\label{fig:velocity_response}
\end{figure}

Figure~\ref{fig:velocity_response} shows the slow-particle fraction and the total response at each orbit for $1/2<\gamma<3$. The upper endpoint corresponds to the slope at which an untruncated density power law first has a divergent central mass. Toward the shallow end, a smaller fraction of dark matter particles moves more slowly than the companion, and faster particles supply most of the drag. For $\gamma=3/2$, the median slow-particle fractions are $0.32$, $0.34$, and $0.32$ for \SourceA{}, \XTE{}, and \Nova{}, respectively. Including faster particles gives $\mathcal V_\gamma=0.71$, $0.64$, and $0.74$. At $\gamma=7/3$, the respective total responses rise to $0.90$, $0.83$, and $0.92$. Equation~(\ref{eq:orbit_response}) converts these responses into orbital density requirements.

\end{document}